\documentclass[pre,aps,10pt,superscriptaddress,twocolumn,floatfix]{revtex4-1}

\usepackage[nice]{nicefrac}
\usepackage{graphicx,color}
\usepackage{amsmath,amssymb,bm,bbm}
\usepackage{amsmath}
\usepackage{braket}
\usepackage{bbold}
\usepackage{float}
\usepackage{comment}

\usepackage[plainpages=false,pdfpagelabels,colorlinks=true,linkcolor=red,urlcolor=blue,citecolor=blue,pdftitle={},pdfauthor={},pdfdisplaydoctitle=true,pdfduplex=DuplexFlipLongEdge]{hyperref}

\definecolor{darkred}{rgb}{0.90,0.2,0.2}
\definecolor{darkgreen}{rgb}{0,0.60,.2}
\definecolor{darkblue}{rgb}{0.1,0.3,1}
\definecolor{grey}{cmyk}{0,0,0,0.25}
\definecolor{orange}{cmyk}{0,0.6,0.8,0}

\begin{document}

\title{Many-Body Ergodicity Breaking from Single-Particle Green's Function}

\author{Sarah Damerow}
\affiliation{Department of Theoretical Physics, J. Stefan Institute, SI-1000 Ljubljana, Slovenia}
\affiliation{Institute for Theoretical Physics, Georg-August-Universit\"at G\"ottingen, 37077 G\"ottingen, Germany}
\affiliation{I. Institute of Theoretical Physics, Department of Physics, University of Hamburg, 22607 Hamburg, Germany\looseness=-1}
\author{Lev Vidmar}
\affiliation{Department of Theoretical Physics, J. Stefan Institute, SI-1000 Ljubljana, Slovenia}
\affiliation{Department of Physics, Faculty of Mathematics and Physics, University of Ljubljana, SI-1000 Ljubljana, Slovenia\looseness=-1}
\author{Miroslav Hopjan}
\affiliation{Department of Theoretical Physics, J. Stefan Institute, SI-1000 Ljubljana, Slovenia}
\affiliation{Institute of Theoretical Physics, Wroclaw University of Science and Technology, 50-370 Wrocław, Poland}

\begin{abstract} 
Although Green's functions are ubiquitous in quantum physics textbooks, they are currently not considered as the main object of studies in many-body ergodicity breaking. Here, we show how to identify the ergodicity breaking transition  from the long-time steady state of single-particle Green's functions in interacting fermionic and bosonic systems. Our construction is based on decomposition the squared modulus of the Green's function  into the operator spreading component and the quasiparticle spatial spreading component. It allows us to define the normalized quasiparticle survival and transition probabilities, which characterize the spatial spreading of an initial quasiparticle excitation. Introducing the fermionic and bosonic versions of the quantum sun model, a paradigmatic model of many-body ergodicity breaking, we show that the orbital-averaged quasiparticle survival probability indeed captures the many-body ergodicity breaking transition in both models.
For fermions at half filling, we show that the latter exhibits behavior analogous to that of the imbalance.
\end{abstract}

\maketitle

\textit{Introduction.}---%
Research on localization effects in disordered quantum systems has been a fundamental topic in condensed matter physics ever since Anderson’s pioneering work$~$\cite{anderson1958absence} and the investigations that followed$~$\cite{edwards_thouless_72,Thouless74,Wegner76}. As the key object of his work, Anderson introduced the single-particle (retarded) Green's function and subsequently considered its expansion series. In the frequency domain, it can be defined as the resolvent, $G^{H}_{ij}(\omega)= \langle j | [(\omega+i\eta)\hat{1}-\hat{H}]^{-1} | i \rangle$, where $\hat{H}$ is the quadratic Hamiltonian and  $|i\rangle$ is a single-particle orbital $i$. Since the seminal work of Anderson, the Green's function has been the subject of many theoretical and numerical studies of disordered systems of various dimensions or on certain graphs$~$\cite{Abrahams1979,Lee1985,AbouChacra1973,Herre2023,DeLuca2014}.

In the time domain, the Green's function of a single, non-interacting particle can be formally defined in second quantization as
\begin{equation}
\label{eq:greens_sp_vac}
    G^{H}_{ij}(t)=-i\theta(t) \langle \emptyset | \hat{c}_j(t)\hat{c}^\dagger_i  \pm\hat{c}^\dagger_i \hat{c}_j(t) | \emptyset \rangle,
\end{equation}
for fermions and bosons, respectively. Here, $|i\rangle=c^{\dagger}_i| \emptyset \rangle$ denotes the state with a single particle in orbital $i$, created from the vacuum $|\emptyset\rangle$, and $\hat{c}_j(t)=e^{i\hat{H}t}\hat{c}_j e^{-i\hat{H}t}$ is the time-evolved annihilation operator $\hat{c}_j$. In first quantization, the Green's function is proportional to the overlap between the time-evolved state $| i(t) \rangle = e^{-i\hat{H}t}| i \rangle$ and the state $| j\rangle $,
\begin{equation}
\label{eq:greens_sp_time}
    G^{H}_{ij}(t)= -i\theta(t)\langle j |e^{-i\hat{H}t}| i \rangle.
\end{equation}
The absolute square of the Green's function gives the single-particle transition probabilities,
\begin{equation}
\label{eq:survival_sp}
    P^{H}_{ij}(t)= \big|G^{H}_{ij}(t)\big|^{2}.
\end{equation}
The properties of the transition probabilities in Eq.$~$\eqref{eq:survival_sp} are given by the properties of the underlying Green's function in Eq.$~$\eqref{eq:greens_sp_vac}. In an Anderson localized system, the transitions between far distant orbitals are suppressed by interference effects$~$\cite{anderson1958absence}. Recently, the Anderson localization was revisited and investigated in time domain by the spectral form factor$~$\cite{Sierant2020,suntajs_prosen_21},  the survival and transition probabilities$~$\cite{hopjan2023,hopjan2023scale}, as well as the mean-square displacement$~$\cite{Sierant2020,hopjan2025critical}. It was shown that all the time-dependent quantities are sensitive to the Thouless time $t_{\rm Th}$, the longest physically relevant time scale in a finite system. The localization transition occurs when the single-particle Thouless time scales with system size in the same way as the single-particle Heisenberg time, $t_{\rm Th}(L)\propto t_{H}(L)$$~$\cite{hopjan2025critical}. However, the target of this Letter is not to revisit single particle localization; thus, we are not going to investigate the Green's function in Eq.$~$\eqref{eq:greens_sp_vac} defined on top of the vacuum $| \emptyset \rangle$, but instead, we consider an interacting many-body state with $M$ particles.

Over the past two decades, there has been significant interest in whether the concept of Anderson localization can be extended to generic interacting systems. The question has been addressed from several directions. One direction tries to answer whether the Anderson insulator is stable against weak interactions$~$\cite{Basko06}, which led to the concept now known as many-body localization$~$\cite{alet_laflorencie_18, Abanin2019, Sierant_2025}. Another direction seeks a complete analog of the Anderson transition in Hilbert space, termed the many-body ergodicity breaking transition$~$\cite{suntajs_vidmar_2022,suntajs_deroeck_24}. In both cases, the useful information can be obtained from the Hilbert-space Green's function$~$\cite{Altshuler1997,Roy2019,sutradhar_ghosh_22} defined as $G^{H}_{IJ}(\omega)= \langle J | [(\omega+i\eta)\hat{1}-\hat{H}]^{-1} | I \rangle,$
where $|I\rangle$ is the many-body basis state with $M$ particles. In the time domain, the Green's function can be expressed as the Hilbert space analog of Eq.$~$\eqref{eq:survival_sp}, i.e.,
\begin{equation}
\label{eq:greens_hs_time}
    G^{H}_{IJ}(t)= -i\theta(t)\langle J |e^{-i\hat{H}t}| I \rangle.
\end{equation}
The Hilbert-space transition probabilities are then defined as
\begin{equation}
\label{eq:survival_hs}
    P^{H}_{IJ}(t)= \big|G^{H}_{IJ}(t)\big|^{2}\,.
\end{equation}
They have been studied in the many-body localized regime~\cite{Roy2019,Creed23} and in the context of the ergodicity-breaking transition~\cite{hopjan2023,hopjan2023scale}. In the latter case, the Hilbert-space survival probabilities were shown to be sensitive to the many-body Thouless time, which scales exponentially with the system size at the transition. However, the goal of this Letter is not to revisit the Hilbert-space picture of many-body ergodicity breaking, and we do not study the Green's function defined in Eq.~\eqref{eq:greens_hs_time}. 

In this Letter, we ask whether many-body ergodicity breaking can be obtained from the real-space single-particle object, i.e., the single-particle Green's function. We use the same operator expression as in Eq.$~$\eqref{eq:greens_sp_vac} but evaluated in a many-body state $|I\rangle=c^{\dagger}_{i_1}...c^{\dagger}_{i_M}| 0 \rangle$ with $M$ particles,
\begin{equation}
\label{eq:greens_sp_mb_time}
    \mathcal{G}^{H}_{ij}(t)=-i\theta(t) \langle I | \hat{c}_j(t)\hat{c}^\dagger_i  \pm\hat{c}^\dagger_i \hat{c}_j(t) | I \rangle.
\end{equation}
It is well known that in non-interacting systems, the single-particle Green's function in Eq.$~$\eqref{eq:greens_sp_mb_time} reduces to the single-particle Green's function in Eq.$~$\eqref{eq:greens_sp_vac}, i.e., $\mathcal{G}^{H}_{ij}(t)={G}^{H}_{ij}(t)$. In interacting systems, which are of interest here, this is not the case. 

\begin{figure}[t!]
    \centering
    \includegraphics[width=0.95\linewidth]{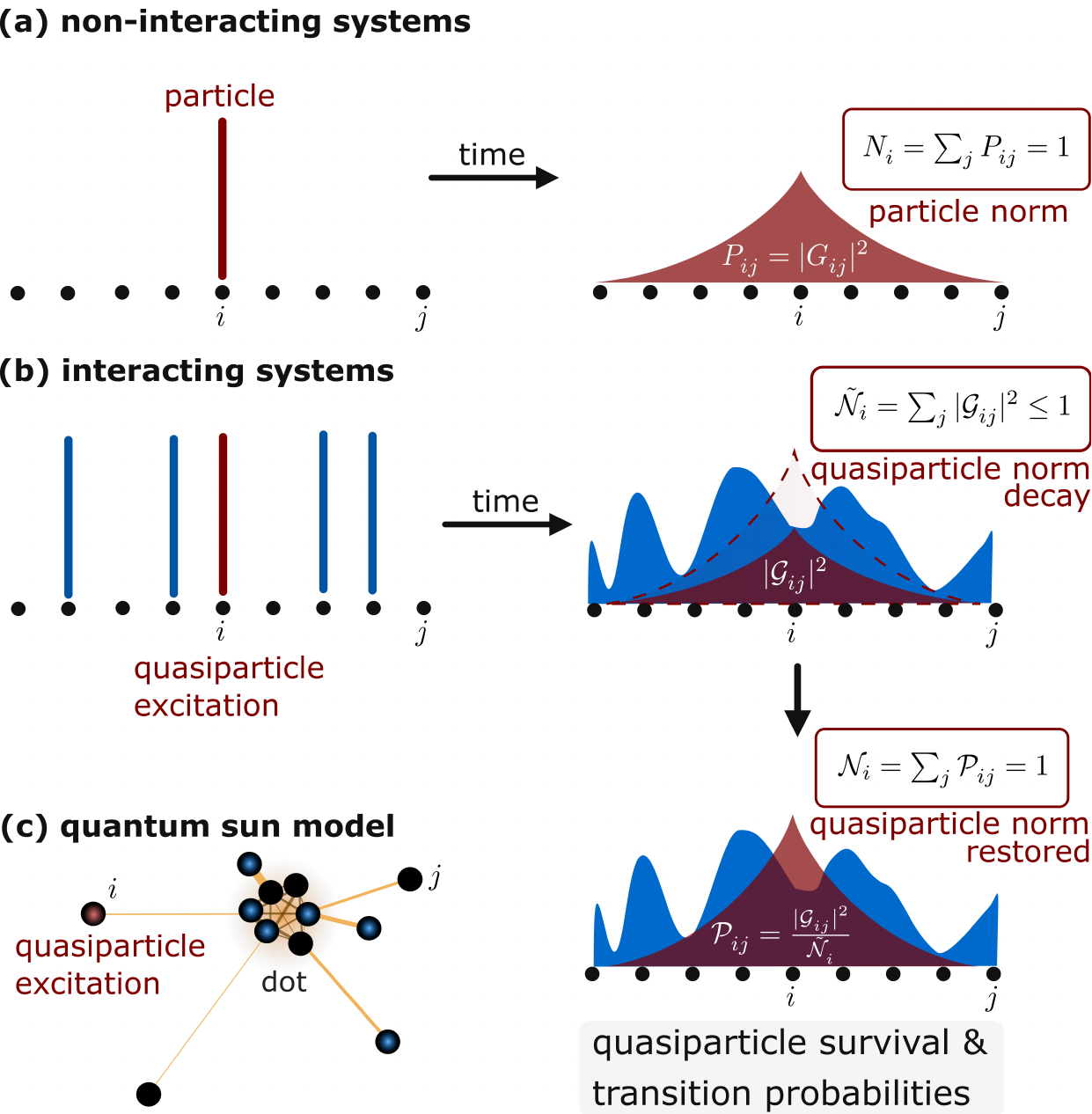}
    \caption{Schematic of survival and transition probabilities in a fermionic system. (a) In a non-interacting system, a particle initially localized at orbital $i$ spreads in time to other sites $j$, but its norm $N_{i}(t)$ is conserved. (b) In an interacting system, a quasiparticle excitation at orbital $i$ evolves in the environment of the many-body non-equilibrium state. Its norm $\tilde{\mathcal{N}}^{}_{i}(t)$ changes (typically \(\tilde{\mathcal{N}}^{H}_i(t)<1\), but can become \(\tilde{\mathcal{N}}^{H}_i(t)>1\) for bosons) as the excitation spreads to other sites $j$ due to quasiparticle norm change. The quasiparticle probability sum rule is restored for $|\mathcal{G}^{}_{ij}(t)|^2$ if divided by the changing $\tilde{\mathcal{N}}^{}_{i}(t)$. This defines the quasiparticle survival and transition probabilities ${\mathcal{P}}_{ij}(t)$. (c) Actual geometry of the quantum sun model, in fermionic formulation at half filling. The solid lines (rays) between the dot orbitals and the outer orbitals correspond to hopping amplitudes between the orbitals, wider widths correspond to larger hopping amplitudes. The interactions in the dot are modeled as a random matrix superimposed with fermionic statistics.}
    \label{fig:sketch}
\end{figure}

As we show below, the squared modulus of the single-particle Green's function alone is insufficient to capture many-body ergodicity breaking and therefore has to be refined. In particular, \( |\mathcal{G}^{H}_{ij}(t)|^2 \), the straightforward generalization of the right-hand side of Eq.~\eqref{eq:survival_sp} to interacting systems, cannot be interpreted as a probability density, because its total norm,
\begin{align}
    \label{eq:normalization}
    \tilde{\mathcal{N}}^{H}_i(t)=\sum_j |\mathcal{G}^{H}_{ij}(t)|^2,
\end{align}
is in general not conserved and may differ from unity. Instead, the single-particle Green's function describes the propagation of a single particle-like, or quasiparticle, excitation, compare Figs.~\ref{fig:sketch}(a) and~\ref{fig:sketch}(b). The deviation of \(\tilde{\mathcal{N}}^{H}_i(t)\) from unity reflects nontrivial operator spreading, i.e., the dynamical generation of higher-order many-body operators beyond the subspace spanned by single-particle creation and annihilation operators$~$\cite{dvorak2021,Dvorak2023}. The Green's function thus captures only the single-particle component of the time-evolved operator, whose norm is in general not conserved$~$\cite{dvorak2021,Dvorak2023,Aryasetiawan24}.

Thus, in the interacting system, the time evolution of $|\mathcal{G}^{H}_{ii}(t)|^2$ at the initial orbital $i$ consists of two contributions: the dynamics of the quasiparticle norm due to operator spreading, and the dynamics of spatial redistribution of the quasiparticle excitation to other orbitals $j$. To extract the latter contribution, we propose a simple correction. We define the quasiparticle survival and transition probabilities as 
\begin{equation}
\label{eq:survival_qp}
    \mathcal{P}^{H}_{ij}(t)=|\mathcal{G}^{H}_{ij}(t)|^2/\tilde{\mathcal{N}}^{H}_i(t),
\end{equation}
see Fig.$~$\ref{fig:sketch}(b). The quasiparticle survival is, by definition, governed only by the spatial redistribution to other orbitals. In the rest of the Letter, we study the properties of the quasiparticle survival probability $\mathcal{P}^{H}_{ii}(t)$ from Eq.~\eqref{eq:survival_qp}.

\textit{Models of many-body ergodicity breaking in fermionic and bosonic systems.}---%
A paradigmatic model of many-body ergodicity breaking is the quantum sun model$~$\cite{suntajs_vidmar_2022,suntajs_deroeck_24,pawlik_zakrzewski_2024,andreoni2026}, which is a qubit-based model composed of $L$ qubits, an ergodic dot with $N$ qubits, coupled to $L'=L-N$ qubits outside the dot with interaction strength governed by a tuning parameter $\alpha$ (see Ref.$~$\cite{pathak2026} for a qudit version). The model originates from studies of the avalanche mechanism of thermalization in disordered spin-1/2 chains$~$\cite{deroeck_huveneers_17, Luitz_17}. It is understood that the model undergoes an ergodic to non-ergodic transition at the critical value of the tuning parameter $\alpha = \alpha_c$$~$\cite{suntajs_vidmar_2022,suntajs_deroeck_24}.

Here, we generalize the quantum sun model to systems of fermions and bosons (with a fixed number of particles), see Fig.$~$\ref{fig:sketch}(c). The reason is twofold. First, most implementations of lattice models in ultra-cold experiments are fermionic and bosonic. Second, the reduction of Eq.$~$\eqref{eq:survival_qp} to the single-particle survival in Eq.$~$\eqref{eq:survival_sp} works strictly for fermions and bosons only~\footnote{In principle, spin models can be mapped onto fermionic models via the Jordan–Wigner transformation. Applied to the standard spin formulation of the quantum sun model, however, this transformation results in a fermionic Hamiltonian that is substantially more complicated than the one constructed directly in terms of fermionic creation and annihilation operators here.}. Our fermionic version of the quantum sun is constructed by a simple replacement of the qubit operators with fermionic creation and annihilation operators. The two qubit levels are replaced by the empty and occupied fermionic orbitals. The bosonic quantum sun then further replaces fermionic operators with bosonic ones. The bosonic orbitals can be occupied simultaneously by several bosons, i.e., in the finite system with $M$ bosons the local occupation can reach up to $M$ bosons. The definitions of the fermionic and bosonic quantum sun models are provided in the End Matter.

\begin{figure}[t!]
    \centering
    \includegraphics[width=0.95\linewidth]{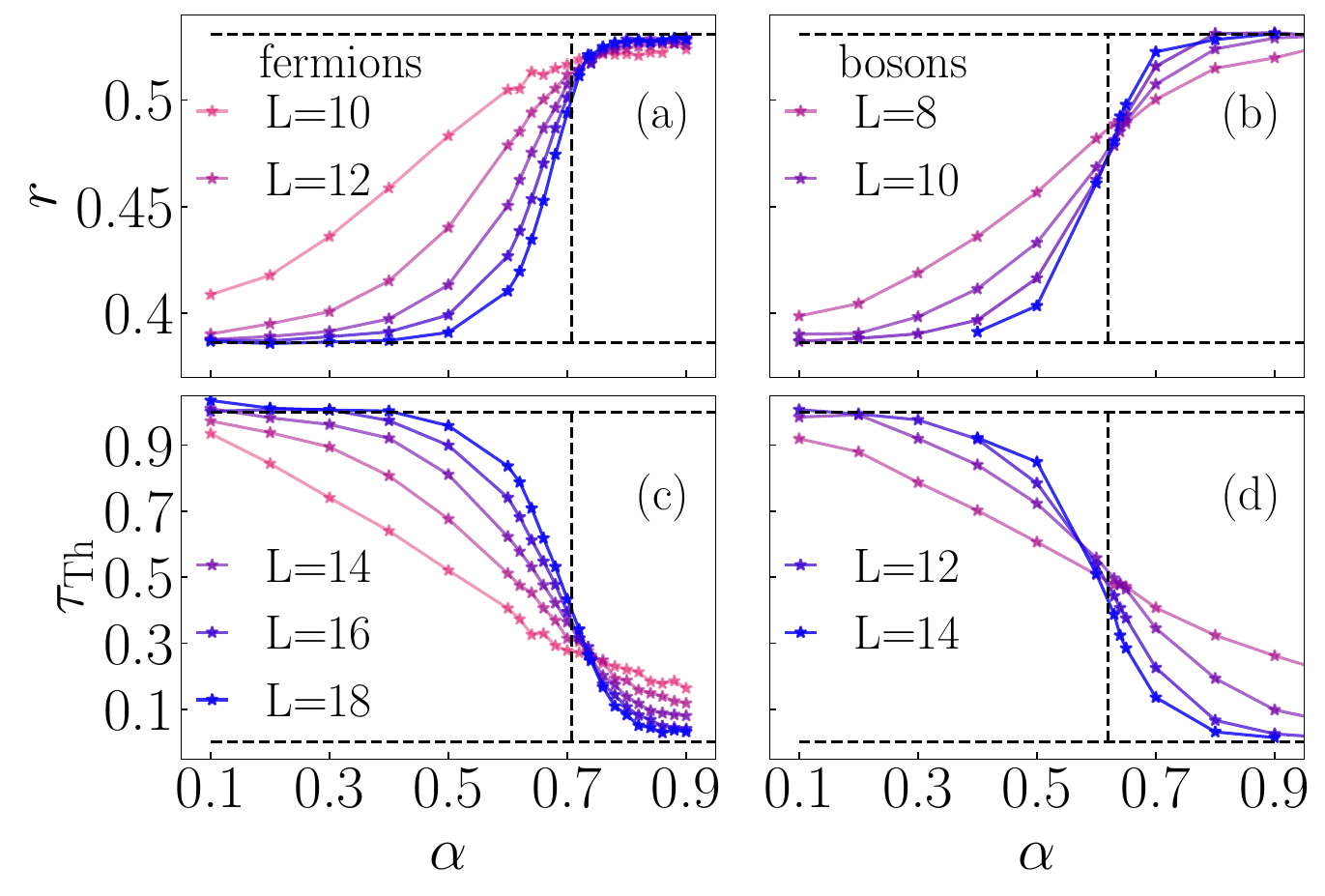}
    \caption{Spectral indicators of ergodicity breaking. (a),\,(b) Gap ratio $r$ and (c),\,(d) scaled Thouless time $\tau_{\rm Th}$, for (a),\,(c) the fermionic and (b),\,(d) the bosonic quantum sun model. The dashed vertical lines denotes the ergodicity breaking transition point from the avalanche prediction for fermions, $\alpha_c^{f,\mathrm{av}}\approx 0.707$, and bosons, $\alpha_c^{b,\mathrm{av}} \approx 0.62$, respectively. We consider $N_r=1000$ of Hamiltonian realizations in all cases except for the largest system size in bosonic quantum sun, where $N_r=100$.}
    \label{fig:spectral_indicators}
\end{figure}

\begin{figure}[b!]
    \centering
    \includegraphics[width=0.95\linewidth]{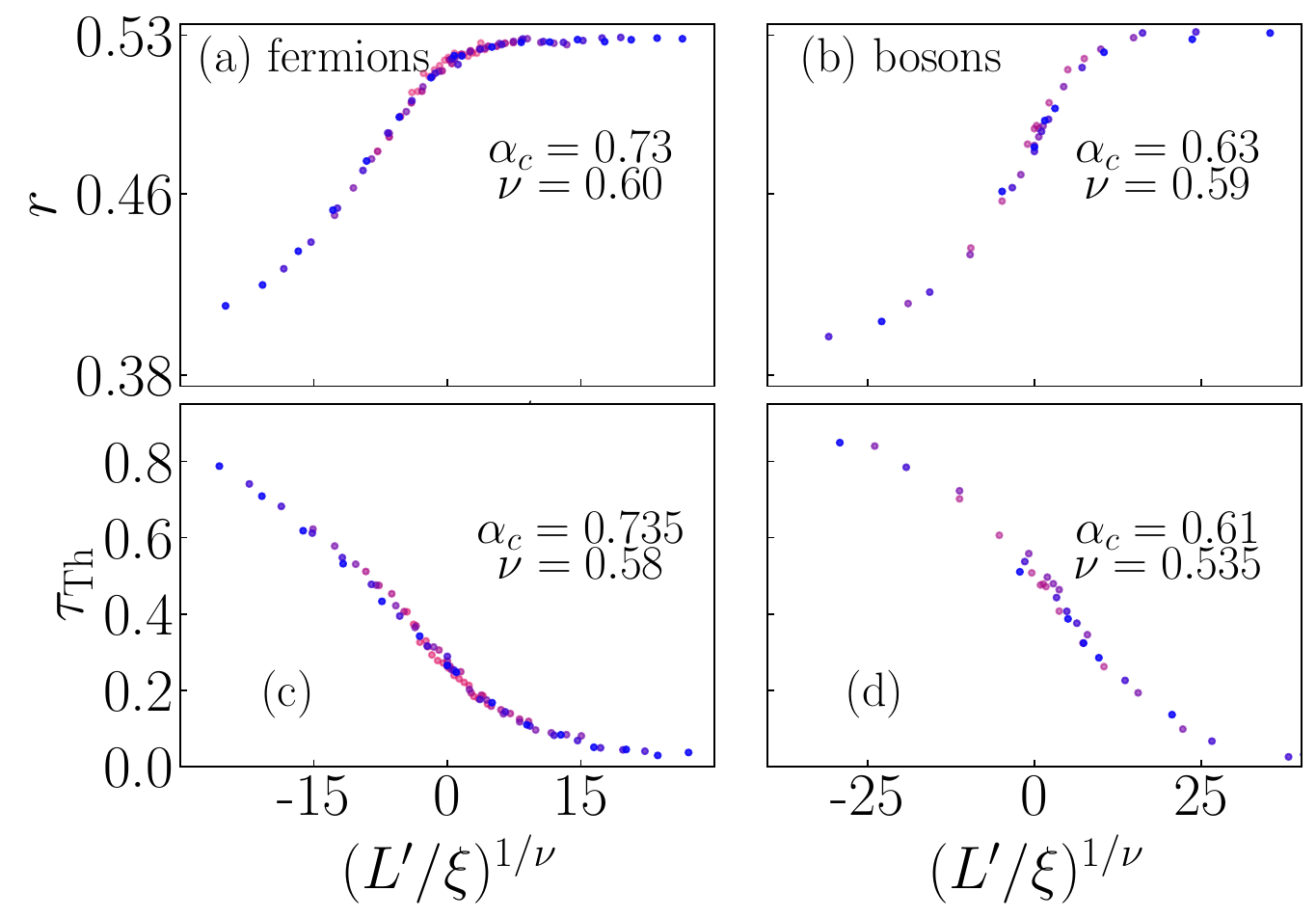}
    \caption{The collapse of spectral indicators of ergodicity breaking. (a),\,(b) Gap ratio $r$ and (c),\,(d) scaled Thouless time $\tau_{\rm Th}$, for (a),\,(c) the fermionic and (b),\,(d) the bosonic quantum sun model.}
    \label{fig:spectral_indicators_collapse}
\end{figure}

Based on the avalanche picture~\cite{deroeck_huveneers_17, Luitz_17, suntajs_vidmar_2022, suntajs_deroeck_24}, we now analytically estimate the position of  the transition points in the fermionic and bosonic quantum sun models. The transition point is determined by the hybridization condition $\mathcal{R}\approx 1$, where $\mathcal{R}$ is the ratio  of the weakest matrix element of the dot-to-outer-orbital interaction and the average level spacing. For the quantum sun models, we obtain $\mathcal{R}\propto\alpha^{L} \sqrt{\rho}$, where $\rho$ is the density of states of many-body levels. For the fermionic case at half filling, $M=L/2$, the Hilbert-space dimension is $\mathcal{D}=\binom{L}{L/2}$ and thus $\rho(\bar{E})\propto 2^{L}/\sqrt{L}$. This leads to the transition point located at $\alpha_c^{f,\mathrm{av}} \propto 1/\sqrt{2} \approx0.707$. For bosons at half filling, the Hilbert-space dimension is ${\mathcal{D}=\binom{L+L/2-1}{L-1}}$. This leads to the density of states $\rho(\bar{E})\propto 3^{L/2}(3/2)^{L}/\sqrt{L}$, which ultimately gives the location of the transition point at $\alpha_c^{b,\mathrm{av}} \propto \sqrt{2}/\sqrt[4]{3^{3}} \approx 0.620$. In Figs.$~$\ref{fig:spectral_indicators} and$~$\ref{fig:spectral_indicators_collapse} of the End Matter, we compare the avalanche predictions with numerical results for spectral indicators such as the gap ratio and the spectral form factor$~$\cite{suntajs_bonca_20a, Sierant2020, suntajs_prosen_21, suntajs_vidmar_2022,hopjan2023scale,Jiricek_26,andreoni2026}. The transition points determined numerically for finite systems, $\alpha_c^{f} \approx 0.73-0.735$ and $\alpha_c^{b}\approx 0.61-0.63$, agree well with the avalanche predictions $\alpha_c^{f,\mathrm{av}} \approx 0.707$ and $\alpha_c^{b,\mathrm{av}}\approx 0.62$. The residual differences can most likely be attributed to finite-size effects.

\textit{Time evolution.}---%
We now turn to the numerical analysis.
Our main focus is the orbital-averaged quasiparticle survival probability,
\begin{equation}
\label{eq:qp_survival_av}
    \mathcal{P}^{H}(t) = \frac{1}{L} \sum_{i=1}^{L} \mathcal{P}^{H}_{ii}(t)\,.
\end{equation}
The definition of $\mathcal{P}^{H}(t)$ is motivated by its qualitative similarities with the imbalance~\cite{Jiricek24,Hopjan2024}, which is one of the most widely used and experimentally relevant$~$\cite{Schreiber15, Luschen17, Bordia17} quantities for detecting ergodicity breaking.
For the fermionic system at half filling, we define the imbalance for the product state $|I\rangle$ as:
\begin{equation}
\label{eq:imbalance}
    \mathcal{I}^{H}(t)=\frac{1}{L} \sum_{i=1}^{L}\mathcal{C}^{H}_{ii}(t),
\end{equation}
where $\mathcal{C}^{H}_{ii}(t)=\frac{4}{L}\big\langle I \big| [\hat{n}_i^H(t)-1/2][\hat{n}_i(0)-1/2]\big| I \big\rangle$ is the local density autocorrelation function. In ergodic systems, the imbalance typically decays to zero at long times, reflecting the loss of memory of the initial state
\footnote{We note that evaluating $\mathcal{I}^{H}(t)$ requires only the time-evolved state $|I(t)\rangle$, through the expectation values of $\hat n_i$. In contrast, evaluating $\mathcal{P}^{H}(t)$ requires matrix elements such as $\langle I(t)|\hat c_i|I^{M+1}_i(t)\rangle$ or $\langle I(t)|\hat c_i^\dagger|I^{M-1}_i(t)\rangle$, where $|I^{M+1}_i(t)\rangle$ and $|I^{M-1}_i(t)\rangle$ are time-evolved states obtained by adding or removing a particle at site $i$ in the initial state, requires an additional $2L$ time evolutions.}.
Still, since the definition of imbalance in bosonic systems is less straightforward, we argue that the quasiparticle survival probability from Eq.~\eqref{eq:qp_survival_av} establishes an alternative diagnostic that overcomes this limitation.

\begin{figure}[b!]
    \centering
    \includegraphics[width=\linewidth]{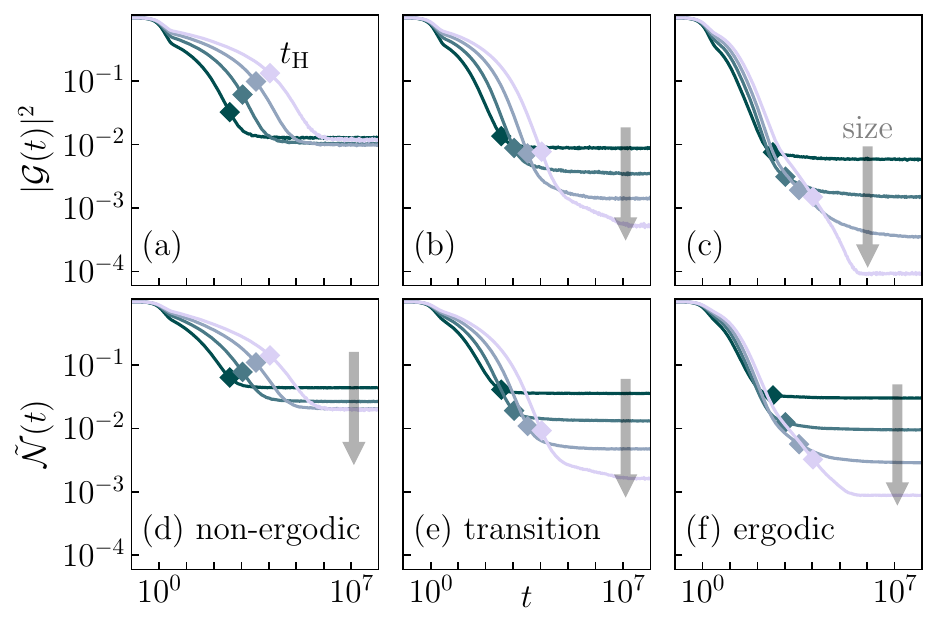}
    \caption{(a)-(c) Orbital-averaged square of the single-particle Green's functions $|\mathcal{G}(t)|^2$, and (d)-(f) its norm $\tilde{\mathcal{N}}(t)$, for the fermionic quantum sun model in (a),\,(d) the non-ergodic regime  at $\alpha=0.6$, (b),\,(e) the transition regime at $\alpha=0.735$, and (c),\,(f) ergodic regime  at $\alpha=0.9$. The arrows denote increasing system size $L=10,12,14,16$, and $t_H$ denotes the Heisenberg time.}
    \label{fig:fQSM-raw-norm}
\end{figure}

\begin{figure}[b!]
    \centering
    \includegraphics[width=\linewidth]{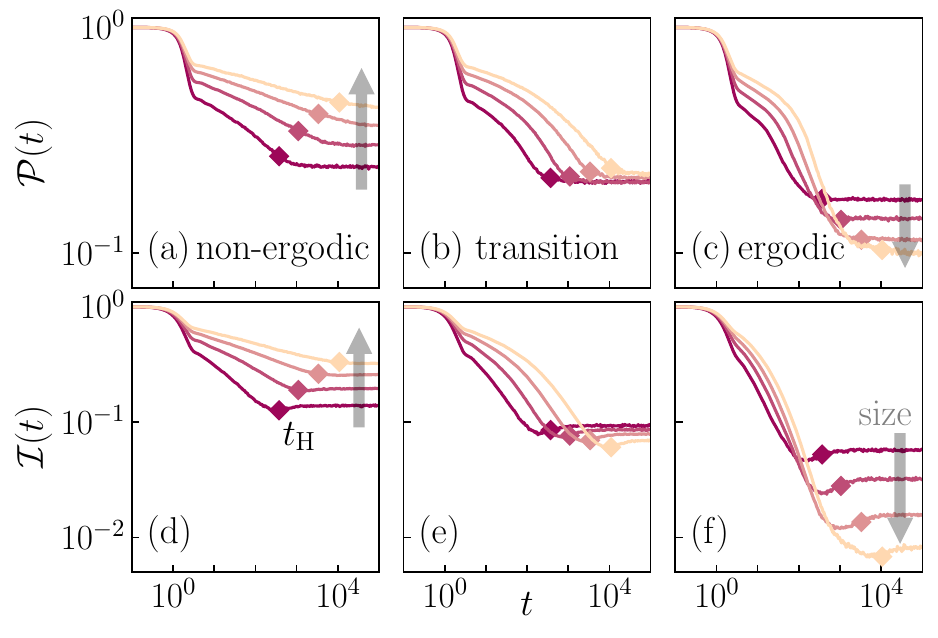}
    \caption{(a)-(c) Orbital-averaged quasiparticle survival probability and (d)-(f) orbital-averaged imbalance for the fermionic quantum sun model in (a),\,(d) the non-ergodic regime at $\alpha=0.6$, (b),\,(e) the transition regime at $\alpha=0.735$, and (c),\,(f) the ergodic regime at $\alpha=0.9$. The arrows denote increasing system size $L=10,12,14,16$, and $t_H$ denotes the Heisenberg time.}
    \label{fig:fQSM-surv-imb}
\end{figure}

For completeness, we also analyze the orbital-averaged squared amplitude of the Green's function and the orbital-averaged norm of the single-particle Green's-function,
\begin{equation}
\label{eq:qp_green_av}
    |\mathcal{G}^{H}(t)|^{2} = \frac{1}{L} \sum_{i=1}^{L} |\mathcal{G}^{H}_{ii}(t)|^2,
    \qquad
    \tilde{\mathcal{N}}^{H}(t)= \frac{1}{L} \sum_{i=1}^{L} \tilde{\mathcal{N}}^{H}_{i}(t).
\end{equation}
We average these quantities, as well as $\mathcal{P}^{H}(t)$ and $\mathcal{I}^{H}(t)$, over the initial states and disorder realizations. Specifically, we define $\mathcal{X}(t)=\langle\langle \mathcal{X}^{H}(t)\rangle_I\rangle_H$, denoting the resulting averages by $\mathcal{I}(t)$, $\mathcal{P}(t)$, $\tilde{\mathcal{N}}(t)$, and $|\mathcal{G}(t)|^{2}$, respectively. These quantities are shown in Figs.~\ref{fig:fQSM-raw-norm} and \ref{fig:fQSM-surv-imb}. To probe highly excited states while minimizing finite-size effects, for each $H$, we choose $|I\rangle$ as the product states whose energies are closest to the mean energy, i.e., $\langle I|H|I\rangle \approx {\rm Tr}(H)/\mathcal{D}$.

We first discuss the properties of $|{\mathcal{G}(t)|}^{2}$ and $\tilde{\mathcal{N}}(t)$ in the different phases of the fermionic quantum sun model; see Fig.$~$\ref{fig:fQSM-raw-norm}. The orbital-averaged square of the Green's function $|{\mathcal{G}(t)|}^{2}$ and the norm $\tilde{\mathcal{N}}(t)$ both relax on time scales much larger than the Heisenberg time $t_{H}$. The Heisenberg time is usually interpreted as the upper bound for the accessible time scales in a finite system. Therefore, we expect that quantities which are not saturating at times smaller than or at least proportional to $t_{H}$ cannot be used for the detection of the system's ergodicity. Indeed, we observe no clearly distinct features in the time evolution of $|{\mathcal{G}(t)|}^{2}$ and $\tilde{\mathcal{N}}(t)$ when comparing different phases.

\begin{figure}[t!]
    \centering
    \includegraphics[width=0.95\linewidth]{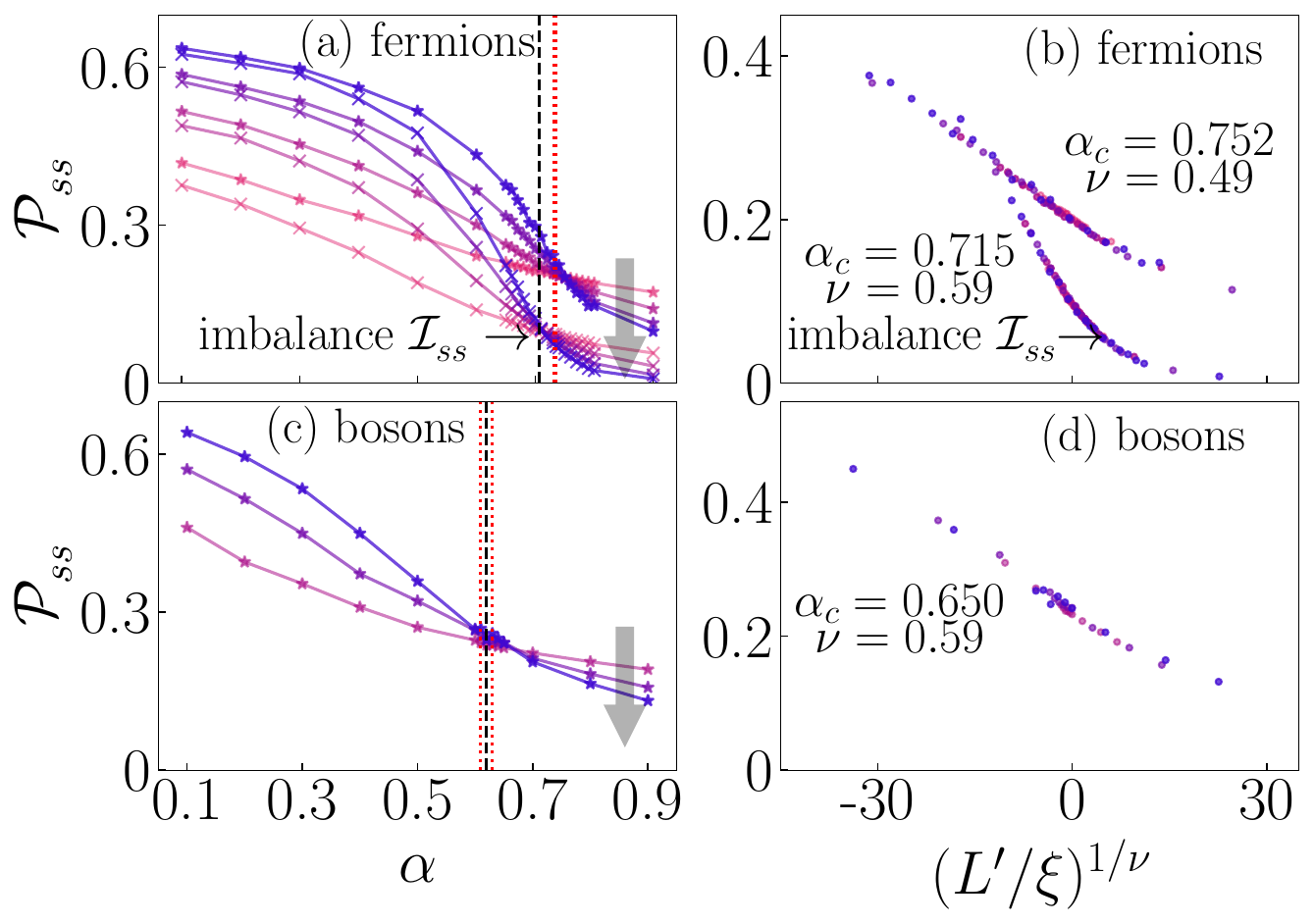}
    \caption{(a),\,(c) Steady-state values of the orbital-averaged quasiparticle survival probability $\mathcal{P}_{ss}$ of the fermionic and bosonic quantum sun model. In (a) $\mathcal{P}_{ss}$ is also compared to the imbalance $\mathcal{I}_{ss}$. The black dashed vertical lines denote the ergodicity breaking transition point from the avalanche mechanism for fermions, $\alpha_c^{f,\mathrm{av}}\approx 0.707$, and bosons, $\alpha_c^{b,\mathrm{av}} \approx 0.62$, respectively. The dashed vertical red lines denote the ergodicity breaking transition point for fermions $\alpha_c^{f}\approx 0.73-0.735$ and bosons $\alpha_c^{b} \approx 0.61-0.63$, respectively, determined from the spectral measures, see End Matter. (b),\,(d) Collapse of quantities from panels (a),\,(c), respectively, with $\xi=[\ln(\alpha/\alpha_c)^2]^{-\nu}$; see End Matter for the details of collapse procedure.  The arrows denote increasing system size $L=10,12,14,16$ and $L=8,10,12$ for fermions and bosons, respectively.} 
    \label{fig:steady-state-vals}
\end{figure}

In contrast to the orbital-averaged square of the Green's function $|{\mathcal{G}(t)|}^{2}$ and the norm $\tilde{\mathcal{N}}(t)$, the orbital-averaged quasiparticle survival probability $\mathcal{P}(t)$ saturates within Heisenberg time $t_{H}$; see Figs.$~$\ref{fig:fQSM-surv-imb}(a)-\ref{fig:fQSM-surv-imb}(c). This feature is similar to the one for the imbalance $\mathcal{I}(t)$, see Figs.$~$\ref{fig:fQSM-surv-imb}(d)-\ref{fig:fQSM-surv-imb}(f). This suggests that, like the imbalance, the orbital-averaged quasiparticle survival probability $\mathcal{P}(t)$ satisfies a necessary condition for an indicator of ergodicity breaking. Below, we show that $\mathcal{P}(t)$ and $\mathcal{I}(t)$ also behave similarly at late times.

\textit{Late time and steady state values.}---We study the late-time values of the quasiparticle survival probability and of the imbalance.
On the one hand, in the non-ergodic regime, see Figs.$~$\ref{fig:fQSM-surv-imb}(a) and$~$\ref{fig:fQSM-surv-imb}(d), the late-time values of both quantities grow with system size. On the other hand, in the ergodic regime, see Figs.$~$\ref{fig:fQSM-surv-imb}(c) and$~$\ref{fig:fQSM-surv-imb}(f), the late-time values of both quantities decrease with system size. At the transition point, see Figs.$~$\ref{fig:fQSM-surv-imb}(b) and$~$\ref{fig:fQSM-surv-imb}(e), the steady-state values show almost no system-size dependence and seem to saturate to a finite sub-maximal value with increasing system size. We observe that the saturation occurs from below and above for $\mathcal{P}(t)$ and $\mathcal{I}(t)$, respectively, which may be caused by different finite-size effects that each quantity experiences. 

In Fig.$~$\ref{fig:steady-state-vals}(a), we plot the late-time steady-state values ${\mathcal{P}}_{ss}$ and ${\mathcal{I}}_{ss}$ of the quasiparticle survival probability and of the imbalance, respectively, as a function of the tuning parameter $\alpha$. We confirm the trends from Fig.$~$\ref{fig:fQSM-surv-imb}. While in the ergodic phase, $\alpha>0.75$, both quantities decrease towards zero value, in the non-ergodic phase, $\alpha<0.71$, both quantities increase towards value one. In the vicinity of the transition, $0.71<\alpha<0.75$, there is a crossing point of both ${\mathcal{P}}_{ss}$ and ${\mathcal{I}}_{ss}$. 

As for the spectral indicators in the End Matter, we perform scaling collapses of ${\mathcal{P}}_{ss}$ and ${\mathcal{I}}_{ss}$, see Fig.$~$\ref{fig:steady-state-vals}(b). We obtain the transition points $\alpha_c^{f,\mathcal{I}} \approx 0.715$ and $\alpha_c^{f,\mathcal{P}} \approx 0.752$, which differ only by a few percent from the transition point obtained from spectral indicators, $\alpha_c^{f} \approx 0.73-0.735$.

Finally, we analyze ${\mathcal{P}}_{ss}$ in the bosonic model. Here, unlike the imbalance, which is not well defined, the quasiparticle survival probability is straightforwardly obtained. Figure$~$\ref{fig:steady-state-vals}(c) shows ${\mathcal{P}}_{ss}$ as a function of $\alpha$, with a crossing point close to the transition point obtained from the spectral indicators, $\alpha_c^{b}\approx 0.61-0.63$. The scaling collapses of ${\mathcal{P}}_{ss}$ in Fig.$~$\ref{fig:steady-state-vals}(d) yields $\alpha_c^{f,\mathcal{P}} \approx 0.65$, which again differs by only a few percent from this value.

\textit{Conclusions.}--- In this Letter, we have introduced the quasiparticle survival and transition probabilities, two quantities based on the single-particle Green's function that probe nonequilibrium dynamics and transport in interacting systems. We have investigated their behavior following quenches from many-body product states in fermionic and bosonic quantum sun models. 
In both models, we have shown that the system-size independence of its steady-state value provides a means of identifying the many-body ergodicity breaking transition.

For the fermionic quantum sun at half filling, we have demonstrated that the time evolution of the orbital-averaged quasiparticle survival probability exhibits behavior analogous to that of the imbalance. Unlike the imbalance, however, the quasiparticle survival probability is equally well defined for bosonic systems, allowing us to study fermionic and bosonic systems within the same framework.  More generally, the quasiparticle survival and transition probabilities provide a way to probe non-equilibrium quantum dynamics and transport beyond conventional density-density correlation-based measures, such as the imbalance. In the non-interacting limit, they reduce to the standard single-particle transition and survival probabilities, thereby establishing a common framework for studying transport in non-interacting and interacting systems.

\textit{Acknowledgment.}
We acknowledge support from the Slovenian Research and Innovation Agency (ARIS), Research core funding Grants No.~P1-0044, N1-0273 and J1-50005, as well as the Consolidator Grant Boundary-101126364 of the European Research Council (ERC). M. H. acknowledges support from the Polish National Agency for Academic Exchange (NAWA)’s Ulam Programme (project BNI/ULM/2024/1/00124). We gratefully acknowledge the High Performance Computing Research Infrastructure Eastern Region (HCP RIVR) consortium~\cite{vega1} and European High Performance Computing Joint Undertaking (EuroHPC JU)~\cite{vega2} for funding this research by providing computing resources of the HPC system Vega at the Institute of Information sciences~\cite{vega3} and the resources at Wroclaw Centre for Networking and Supercomputing.

\bibliographystyle{biblev1}
\bibliography{bib,references,references1,references2,references3,references4,references5,references6}

\onecolumngrid
\begin{center}
{\large \bf End matter}\\
\end{center}
\twocolumngrid

\textit{Appendix A: Details of the models.}---%
We consider a fermionic and bosonic generalization of the qubit-based quantum sun model with $U(1)$ symmetry$~$\cite{andreoni2026}. The fermionic quantum sun model is defined as 
\begin{equation}
    \label{eq:qsun:U1_f} 
    H = H_{\mathrm{f.dot}}^{U(1)} + \sum_{j=0}^{L'-1} \epsilon_j n_j + \frac{g_0}{2}\sum_{j=0}^{L'-1} \alpha^{u_j} \left(c_{n(j)}^\dagger c_j + c_j^\dagger c_{n(j)}\right),
\end{equation}
and the bosonic quantum sun is defined as 
\begin{equation}
    \label{eq:qsun:U1_b}
    H = H_{\mathrm{b.dot}}^{U(1)} + \sum_{j=0}^{L'-1} \epsilon_j n_j+ \frac{g_0}{2}\sum_{j=0}^{L'-1}  \alpha^{u_j}\sum_{m=1}^{M}\left(c_{n(j)}^\dagger c_j + h.c.\right)^{m}.
\end{equation}
The two sums in Eqs.$~$\eqref{eq:qsun:U1_f} and$~$\eqref{eq:qsun:U1_b} run over $L'$ fermionic/bosonic orbitals outside the ergodic dot. The index $n(j)$ in the last sums of  Eqs.$~$\eqref{eq:qsun:U1_f} and$~$\eqref{eq:qsun:U1_b} denotes a randomly chosen fermionic/bosonic orbital inside the dot to which the outer fermionic/bosonic orbital (with index $j$) is coupled to, with amplitude $g_0\alpha^{u_j}$. Here, $u_j$ denotes the distance of the $j$th outer fermionic/bosonic orbital from the ergodic dot. It is drawn uniformly from the interval $[j - \zeta_j,\, j + \zeta_j]$ with $\zeta_j>0$ for $j>0$, while $u_0=0$. In addition, each outer fermionic/bosonic orbital experiences a random electric potential $\epsilon_j$, drawn uniformly from the range $[W - \delta W,\, W + \delta W]$. 

We note that the last term of the bosonic quantum sun contains an additional sum over $m$. The higher $m$ contributions represent multi-boson processes and are necessary to induce ergodicity, and thus for the ergodicity breaking transition to occur. Without the multi-boson processes, we observe a flow towards non-ergodic behavior. 

The Hamiltonians $H_{\mathrm{f.dot}}^{U(1)}$ and $H_{\mathrm{b.dot}}^{U(1)}$ represent the fermionic/bosonic ergodic dot, respectively. 
To understand how the dot Hamiltonians are constructed in the fermionic and bosonic systems, we first review how it is constructed for the qubit-based quantum sun with $U(1)$ symmetry$~$\cite{andreoni2026} and introduce its novel operator representation. The operator representation then serves as a base for the construction of the dot Hamiltonian in the fermionic system to account for fermionic signs.

The internal (dot) degrees of freedom of the sun are modeled by a random matrix, just like in the qubit-based quantum sun model$~$\cite{andreoni2026}. Considering only internal degrees of freedom, the Hilbert space has dimension $\mathcal{D}'=2^N$ and the dot Hamiltonian is proportional to the random matrix $H_{\mathrm{dot}} \propto \gamma R'_\mathrm{dot}$. Here $R'_\mathrm{dot}= (A + A^{T})/\sqrt{2}$ and $A$ is a real matrix whose elements $A_{ij}$ are independently sampled from a normal distribution, i.e., $R'_\mathrm{dot}$ is drawn from the Gaussian Orthogonal Ensemble (GOE) of matrices of dimension ${2^N\times 2^N}$. 

In $U(1)$ symmetric systems, we set those elements of the matrix to zero that represent processes between basis states that break the $U(1)$ symmetry, i.e., ${R'_\mathrm{dot} \rightarrow {R'}^{U(1)}_\mathrm{dot}}$. Finally, we can write the dot Hamiltonian as ${{H'}_{\mathrm{dot}}^{U(1)} \propto \gamma {R'}_{\mathrm{dot}}^{U(1)}}$. To give an example, for ${N=3}$, the matrix ${R'}_{\mathrm{dot}}^{U(1)}$ contains only ${1^{2}+3^{2}+3^{2}+1^{2}=20}$ non-zero elements out of all ${(2^{3})^{2}=64}$ elements.

Each element of the random matrix ${({R'}_{\mathrm{dot}}^{U(1)})_{I'J'} = r_{I',J'}}$ in the basis of the Hilbert space $\mathcal{H'}$ can be represented as a matrix element of multi-body spin operators,
$| I'\rangle {R'}_{\mathrm{dot}}^{U(1)}  \langle J' |= r_{I',J'} F_{I',J'}(\hat{S}_{j}^{+},\hat{S}_{j}^{-},\hat{S}_{j}^{z})$,
where $r_{I',J'}$ is a random matrix element and $F_{I',J'}(...)$ is a general function. For the qubit quantum sun, the operator function $F_{I',J'}$ can be chosen such that it gives the non-zero matrix element only for the corresponding states $I'$ and $J'$. In this way, we obtain an operator representation of the dot Hamiltonian,
\begin{equation}
 {{\hat{R}}}_{\mathrm{dot}}^{U(1)}  = \sum_{I',J'} r_{I',J'} F_{I',J'}(\hat{S}_{j}^{+},\hat{S}_{j}^{-},\hat{S}_{j}^{z}).
\end{equation}
With this operator representation we can represent the operator in any basis. Considering the basis of the half-filled system, i.e., the basis $| I\rangle$ on the Hilbert space of dimension ${\mathcal{D}={{L} \choose{L/2}}}$, the matrix elements of ${R}_{\mathrm{dot}}^{U(1)}$ representing the dot operator on the Hilbert space $\mathcal{H}$ are
$({R}_{\mathrm{dot}}^{U(1)})_{IJ}= \langle I | \sum_{I',J'} r_{I',J'} F_{I',J'}(\hat{S}_{j}^{+},\hat{S}_{j}^{-},\hat{S}_{j}^{z})| J\rangle$.
Finally, the dot Hamiltonian is obtained by ${H_{\mathrm{dot}}^{U(1)} = \gamma {R}_{\mathrm{dot}}^{U(1)}/||{R}_{\mathrm{dot}}^{U(1)}||}$ to account for the canonical Hilbert--Schmidt normalization and is equivalent to the construction from Ref.$~$\cite{andreoni2026}.

To construct the dot Hamiltonian for the fermionic model, the spin operators are simply replaced by the fermionic creation and annihilation operators,
$F_{I,J}(\hat{S}_{j}^{+},\hat{S}_{j}^{-},\hat{S}_{j}^{z}) \rightarrow F_{I,J}(\hat{c}_j^{\dagger},\hat{c}_j^{},\hat{n}_j^{})$.
Then the matrix elements of ${R}_{\mathrm{f.dot}}^{U(1)}$ representing the fermionic dot operator on the Hilbert space $\mathcal{H}$ are
\begin{equation}
 ({R}_{\mathrm{f.dot}}^{U(1)})_{IJ}= \langle I | \sum_{I',J'} r_{I',J'} F_{I',J'}(\hat{c}_j^{\dagger},\hat{c}_j^{},\hat{n}_j^{})| J\rangle.
\end{equation}
The difference between the matrices ${R}_{\mathrm{dot}}^{U(1)}$ and ${R}_{\mathrm{f.dot}}^{U(1)}$ is in the superimposed fermionic statistics.
We note that, by empirical experience, the dot Hamiltonian comprises a weaker bath in fermionic statistics than in the qubit-based quantum sun model with $U(1)$ symmetry. For the latter, a bath of ${N=3}$ orbitals suffices$~$\cite{andreoni2026}, while for the fermionic model considered here the number of bath orbitals is chosen to be $N=6$. We set the system parameters in our half-filled fermionic model with ${\mathcal{D}={{L} \choose{L/2}}}$ to: $N=6$, $W=0.5$, $\delta W=1$, $g_0=-0.5$, $\gamma=0.5$, $\zeta_j=0.2$.

The bosonic dot Hamiltonian is also represented as a sum of multi-body operators. Here, we construct a sum of all bosonic operators preserving $U(1)$ symmetry of the form $\hat{c}_j^{\dagger}\hat{c}_i^{}$ and $\hat{c}_k^{\dagger} \hat{c}_l^{} \hat{c}_j^{\dagger} \hat{c}_i^{}$, and their conjugations, $\hat{n}_j^{}$ and $\hat{n}_j^{}\hat{n}_i^{}$. The indices $i,j,k,l$ are restricted to the orbitals of the dot. Each of these operators has an associated random number with variance $2$ or $1$ when it represents a diagonal or off-diagonal element of ${R}_{\mathrm{b.dot}}^{U(1)}$, respectively, in the basis $|I\rangle$ on the Hilbert space of dimension ${\mathcal{D}=\binom{L+L/2-1}{L-1}}$. We found that $N=4$ is sufficient for the dot to be a good bath. We set the system parameters in our model to: $N=4$, $W=0$, $\delta W=1$, $g_0=0.2$, $\gamma=1$, $\zeta_j=0.2$.

\textit{Appendix B: Transition points from spectral measures.}---%
Having defined the fermionic and bosonic quantum sun models in Appendix A, we determine the value of their ergodicity breaking transition points by the means of the standard spectral measures~\cite{suntajs_vidmar_2022,suntajs_deroeck_24}, such as the average gap ratio and the spectral form factor.

We start with the analysis of the mean gap ratio $r$~\cite{oganesyan_huse_07}, which is defined for an eigenlevel $\mu$ as
$r_\mu = \frac{\min\{\delta E_\mu, \delta E_{\mu-1}\}}{\max\{\delta E_\mu, \delta E_{\mu-1}\}}$.
Here, $\delta E_\mu = E_{\mu+1} - E_\mu$ is the spacing between the eigenlevels $\mu$ and $\mu-1$, respectively. 
We target eigenlevels $\mu$ close to the mean energy ${\bar{E} = {\rm tr}(H)/\mathcal{D}}$. To obtain a good representative value of the gap ratio, we consider the average 
$r = \langle \langle r_\mu \rangle_\mu \rangle_H$ by first averaging over $N_{\rm eig}=500$ eigenstates near the center of the spectrum for each Hamiltonian realization, denoted by $\langle \cdots \rangle_\mu$, and then over an ensemble of spectra for different Hamiltonian realizations, denoted by $\langle \cdots \rangle_H$. In the ergodic phase, the GOE prediction is $r_{\rm GOE}\approx 0.5307$~\cite{atas_bogomolny_13}, while the prediction for energy levels with Poissonian statistics is $r_{\rm Poisson} = 2\ln 2 - 1 \approx 0.3863$~\cite{oganesyan_huse_07}. 

In Figs.$~$\ref{fig:spectral_indicators}(a) and$~$\ref{fig:spectral_indicators}(b), we show the average gap ratio $r$ as a function of the tuning parameter $\alpha$ for the fermionic and bosonic quantum sun, respectively. For fermions, we observe a flow to Poisson and GOE statistics for $\alpha<0.73$ and $\alpha >0.75$, respectively. For bosons, we observe a flow to the Poisson and GOE statistics for $\alpha<0.62$ and $\alpha >0.64$, respectively. 

To determine $\alpha_c$, we perform the finite-size scaling collapse of the results from Figs.~\ref{fig:spectral_indicators}(a) and~\ref{fig:spectral_indicators}(b). We use the ansatz of Ref.~\cite{swietek_hopjan_25} for the correlation length, i.e., $\xi=[\ln(\alpha/\alpha_c)^2]^{-\nu}$, where $\nu$ is the critical exponent, and plot the results as a function of $(L'/\xi)^{1/\nu}$. We note that, instead of $L$, we consider $L'=L-N$ as a scaling variable to remove the finite-size effects of the dot. The optimal scaling collapses, which are given by the minimization of the cost function~\cite{suntajs_bonca_20b}, are reported in Figs.~\ref{fig:spectral_indicators_collapse}(a) and~\ref{fig:spectral_indicators_collapse}(b) for fermions and bosons, respectively. For fermions, we obtain $\alpha_c^{r} \approx 0.73$ and $\nu^{r} \approx 0.63$, and for bosons, we obtain $\alpha_c^{r} \approx 0.63$ and $\nu^{r} \approx 0.59$. We note that, as argued in Ref.~\cite{swietek_hopjan_25}, the exponent $\nu$ is expected to be $\nu=1$ in the thermodynamic limit, and the observed $\nu<1$ is likely a finite-size effect.

We further study the long-range spectral correlations, i.e., the spectral properties beyond the gap ratio that only involves nearest neighbor levels. To this end, we consider the spectral form factor (SFF)$~$\cite{suntajs_bonca_20a, Sierant2020, suntajs_prosen_21, suntajs_vidmar_2022,hopjan2023scale,Jiricek_26}. We first perform the standard unfolding procedure, i.e., we define the cumulative spectral function $\mathcal{G}(E) = \sum_{\mu}\Theta(E-E_{\mu, H})$, where $\Theta$ is the unit step function. This function is then smoothed out by fitting a polynomial $g_m(E)$ of degree $m$ to $\mathcal{G}(E)$. We set ${m=3}$ in our study. Finally, the unfolded eigenvalues are defined as $\tilde{E}_{\mu, H} = g_m(E_{\mu, H})$. We note that each of the unfolded spectra is filtered separately. For each unfolded spectrum we construct the normalized SFF$~$\cite{suntajs_bonca_20a},
$
\tilde{K}^{}_n(\tau) = \frac{1}{Z}\Big\langle \Big| \sum_{\mu=1}^{\cal D} \rho( \tilde{E}_{\mu, H}) e^{-i 2\pi\tilde{E}_{\mu, H} \tau} \Big|^2 \Big\rangle_H,
\label{eqn:K_uf}
$
where $\tau$ is the time in units of Heisenberg time. Here, $Z=\langle\sum_{\mu}|\rho(\tilde{E}_{\mu, H})|^2\rangle_H$ is the normalization such that $\tilde{K}^{}_n( \tau \gg1)\approx 1$. Further, $\rho(\tilde{E})$ is a filter function that eliminates the contributions of spectral edges. We use the Gaussian filter~\cite{suntajs_bonca_20a, Sierant2020, suntajs_prosen_21, suntajs_vidmar_2022, hopjan2023scale, Jiricek_26, andreoni2026}, defined as $\rho(\tilde{E}_{\mu, H}) = \exp\{-\frac{(\tilde{E}_{\mu, H}-\bar{E}_{H})^2}{2(\eta \Gamma_{H})^2}\}$, where $\bar{E}_{H}$ and $\Gamma_{H}^2$ are the average energy and the energy variance, respectively, at a given Hamiltonian realization. Finally, a dimensionless parameter $\eta$ controls the effective fraction of eigenstates included in $\tilde{K}^{}_n(\tau)$.  We set $\eta=0.7$ in our study.

The onset of universal behavior, i.e., the agreement with the GOE prediction $\tilde{K}^{{\rm GOE}}_{n}(\tau) = 2\tau-\tau\ln{(2\tau+1)}$, emerges at times larger than the Thouless time $\tau_{{\rm Th}}$$~$\cite{suntajs_bonca_20a, Sierant2020,suntajs_prosen_21, suntajs_vidmar_2022, hopjan2023scale, Jiricek_26,andreoni2026}. To extract the value of $\tau_{\rm Th}$ (note that it is expressed in units of Heisenberg time due to spectral unfolding), we calculate $\tilde{K}^{}_n(\tau)$ for $N_{\tau}=5000$ discrete time steps $\tau_i$ in the logarithmic grid. We further smooth out fluctuations in $\tilde{K}^{}_n(\tau)$ by calculating a running mean over $300$ values of $K_n(\tau_i)$ and interpolating the smoothened $\tilde{K}^{}_n(\tau)$ with $10000$ data points. With the interpolated results at hand, we study the difference between $\tilde{K}^{}_n(\tau)$ and $\tilde{K}^{{\rm GOE}}_{n}(\tau)$, using a deviation measure defined as
$\Delta \tilde{K}(\tau) = |\ln(\tilde{K}^{}_n(\tau)/\tilde{K}^{{\rm GOE}}_{n}(\tau))|$, with $\Delta \tilde{K}(\tau_{{\rm Th}}) = \epsilon$~\cite{suntajs_bonca_20a}. We set ${\epsilon=0.1}$.

In Figs.$~$\ref{fig:spectral_indicators}(c) and$~$\ref{fig:spectral_indicators}(d), we show the scaled Thouless time $\tau_{{\rm Th}}$ as a function of the tuning parameter $\alpha$ for the fermionic and bosonic quantum sun, respectively. For fermions, we observe that $\tau_{{\rm Th}}\rightarrow 0$ for $\alpha >0.75$ while $\tau_{{\rm Th}}\rightarrow 1$ for $\alpha <0.73$. The transition point is signaled by a system-size independent $\tau_{{\rm Th}}$, which emerges close to $\alpha\approx0.74$. 
For bosons, we observe that $\tau_{{\rm Th}}\rightarrow 0$ for $\alpha >0.61$ while $\tau_{{\rm Th}}\rightarrow 1$ for $\alpha <0.59$. The system-size independent $\tau_{{\rm Th}}$, signaling the transition point, emerges close to $\alpha\approx0.6$. We note, however, that the spectral measures for the largest system size considered are averaged over only $100$ Hamiltonian realizations and thus they need not to be fully converged yet. It is likely that the crossing point shifts towards the avalanche predictions $\alpha_c^{b,\mathrm{av}} \approx 0.62$. 

As in the case of the gap ratio, we perform the finite-size scaling collapse of the results from Figs.~\ref{fig:spectral_indicators}(c) and~\ref{fig:spectral_indicators}(d). The optimal scaling collapses, given by the minimization of the cost function~\cite{suntajs_bonca_20b}, are reported in Figs.~\ref{fig:spectral_indicators_collapse}(c) and~\ref{fig:spectral_indicators_collapse}(d) for fermions and bosons, respectively. For fermions, we obtain $\alpha_c^{f,\rm SFF} \approx 0.735$ and $\nu^{\rm SFF} \approx 0.58$. For bosons, we obtain $\alpha_c^{b,\rm SFF} \approx 0.61$ and $\nu^{\rm SFF} \approx 0.535$. These values are close to those estimated from the gap ratio statistics. 

We conclude that both spectral indicators consistently determine the transition points for fermions, $\alpha_c^{f}\approx 0.73-0.735$, and for bosons, $\alpha_c^{b}\approx 0.61-0.63$. These values are only a few percent away from the transition point determined by the avalanche mechanism, i.e., $\alpha_c^{b,\mathrm{av}}\approx 0.707$ and $\alpha_c^{c,\mathrm{av}}\approx 0.62$ for fermions and bosons, respectively.
\end{document}